\documentclass[prl,twocolumn,showpacs,floatfix,amsmath,nofootinbib,amssymb,floatfix]{revtex4}
\usepackage{graphicx,color,dcolumn,booktabs,bm}
\usepackage{longtable,lscape}
\usepackage{txfonts}
\usepackage{overpic}
\usepackage{amssymb}
\usepackage{indentfirst}
\usepackage{feynmf}   %{feynmp}
\usepackage{slashed}  %for Feynman symbols
\usepackage{cases}
\usepackage{color}
\usepackage{multirow}
\usepackage{epstopdf}
\usepackage{float}
\usepackage{graphicx,color,dcolumn,booktabs,bm}
\usepackage[colorlinks, citecolor=blue,anchorcolor=red,menucolor=red, linkcolor=red,filecolor=red,runcolor=red,urlcolor=blue,frenchlinks=red]{hyperref}

\graphicspath{{Figures/}} %

\begin{document}
%\begin{CJK}{GBK}{}

\title{Determining Whether $X(3872)$ Lies Above or Below the $D^0\bar D^{*0}$ Threshold}

\author{Yin Huang$^{1}$}\email{huangy2019@swjtu.edu.cn}
\author{Xurong Chen$^{2,3,4}$} \email{xchen@impcas.ac.cn}
\affiliation{$^{1}$School of Physical Science and Technology, Southwest Jiaotong University, Chengdu 610031,China}
\affiliation{$^{2}$Southern Center for Nuclear-Science Theory (SCNT), Institute of Modern Physics, Chinese Academy of Sciences, Huizhou 516000, China}
\affiliation{$^{3}$Institute of Modern Physics, Chinese Academy of Sciences, Lanzhou 730000, China }
\affiliation{$^{4}$School of Nuclear Science and Technology, University of Chinese Academy of Sciences, Beijing 100049, China}

\begin{abstract}
In this Letter, we propose a model-independent kinematic method to determine whether the \(X(3872)\) mass lies above or at/below the \(D^0\bar D^{*0}\) threshold, without relying on the poorly known \(D^{*0}\) width. The method exploits the Jacobian peak in the \(X(3872)\to D^0\bar D^{*0}\) decay channel, with the \(X(3872)\) produced in \(B\)-meson decays or \(e^+e^-\) collisions.
We find that, above threshold, a finite Jacobian peak emerges at the kinematic endpoint, accompanied by an additional peak whose position depends on the decay channel. Both peaks disappear below threshold, while the endpoint peak also vanishes exactly at threshold. Although this method cannot determine the precise mass of the \(X(3872)\), it provides a direct diagnostic of whether its mass lies above or at/below threshold. Notably, for a mass within 38 keV above threshold, the Jacobian peak is significantly enhanced while remaining finite, potentially facilitating its experimental observation.  In light of the existing experimental results, we strongly encourage the CMS Collaboration to search for the Jacobian peak in the $B\to X(3872)K\to D^0\bar D^{*0}K$ process. For other production processes, the angular differential cross section at $\theta=\pi/2$ should first be examined, since the reaction amplitude may vanish sufficiently rapidly at the kinematic endpoint to suppress the Jacobian peak.
\end{abstract}

%\pacs{14.20.Pt, 12.39.Pn}
\maketitle
\textit{Introduction}---The first exotic candidate, $X(3872)$, was discovered by the Belle Collaboration in 2003 in the $\pi^+\pi^-J/\psi$ invariant-mass spectrum~\cite{Belle:2003nnu}, with its decay pattern suggesting a four-quark configuration. Its existence was subsequently confirmed by the CDF, D0, and BaBar Collaborations~\cite{CDF:2003cab,D0:2004zmu,BaBar:2004oro}. In 2013, the LHCb Collaboration established its quantum numbers as $J^{PC}=1^{++}$ through an angular analysis, excluding the only remaining alternative, $J^{PC}=2^{-+}$, at a significance exceeding $8\sigma$~\cite{LHCb:2013kgk,CDF:2006ocq,BaBar:2010wfc}. Besides being produced in $B$-meson decays and hadronic collisions, $X(3872)$ has also been observed in $e^+e^-$ annihilation via $e^+e^-\to\gamma X(3872)$ and $\omega X(3872)$~\cite{BESIII:2013fnz,BESIII:2022bse}. The 2026 PDG lists 22 decay modes, of which only six have been experimentally established: $\pi^+\pi^-J/\psi$~\cite{Belle:2003nnu,CDF:2003cab,D0:2004zmu,BaBar:2004oro}, $J/\psi\omega$~\cite{Belle:2005lfc,BaBar:2012nxg,BESIII:2019qvy}, $J/\psi\rho^0$~\cite{Belle:2005lfc,LHCb:2022jez}, $\pi^0\chi_{c1}$~\cite{Belle:2019jeu}, $D^0\bar D^0\pi$~\cite{Belle:2006olv}, and $D^0\bar D^{*0}$ or $D^{*0}\bar D^0$~\cite{BaBar:2007cmo,Belle:2023zxm,Belle:2008fma,BESIII:2020nbj}, while only upper limits are available for the remaining modes~\cite{ParticleDataGroup:2026mpi}.

Of particular interest are the comparable branching fractions of $X(3872)\to J/\psi\pi^+\pi^-$ and $X(3872)\to J/\psi\pi^+\pi^-\pi^0$, predominantly proceeding through $\rho^0J/\psi$ and $\omega J/\psi$, respectively. Since the former violates isospin while the latter conserves it, their comparable rates indicate an unusually large isospin violation in $X(3872)$ decays~\cite{Belle:2005lfc,BaBar:2010wfc,BESIII:2019qvy}. This effect was further investigated by the LHCb Collaboration through an analysis of the dipion invariant-mass spectrum and the relative amplitude of the two channels~\cite{LHCb:2022jez}. Given its proximity to the $D\bar D^*/D^*\bar D$ thresholds, $X(3872)$ is widely regarded as a promising hadronic molecular candidate. In this picture, the isospin-violating decays have been studied extensively, with the neutral-charged channel mass splitting generating a sizable isovector component in the molecular wave function, particularly for a shallow bound state~\cite{Tornqvist:2004qy,Li:2012ss}. Their decay amplitudes have also been investigated using hadronic loops~\cite{Wu:2021udi,Dong:2008gb} and coupled-channel effective field theories~\cite{Meng:2021kmi}, relating the isospin-breaking effects to the internal structure of $X(3872)$.

Beyond its isospin-violating decays, the molecular picture of \(X(3872)\) offers a natural explanation for several other observations. Its proximity
to the \(D^0\bar D^{*0}\) threshold leads to a non-Breit-Wigner line shape, which is further affected by the finite width of the constituent \(D^{*0}\)
meson~\cite{Braaten:2007dw,Braaten:2005jj}. The observed open-charm decays, \(X(3872)\to D^0\bar D^{*0}+\mathrm{c.c.}\)~\cite{BaBar:2007cmo,Belle:2023zxm,Belle:2008fma,BESIII:2020nbj}
and \(X(3872)\to D^0\bar D^0\pi^0\)~\cite{Belle:2006olv}, provide complementary probes of its molecular components and three-body dynamics.
Furthermore, the measured radiative decay-rate ratio~\cite{BaBar:2008flx,Belle:2011wdj,LHCb:2014jvf} does not necessarily exclude a predominantly
molecular structure, as these transitions can receive significant short-distance contributions~\cite{Guo:2014taa}. The sizable prompt production
rate in high-energy hadron collisions~\cite{Bauer:2004bc,CMS:2013fpt}, initially considered a challenge to the molecular interpretation~\cite{Bignamini:2009sk},
can also be accommodated by accounting for the relevant momentum scales~\cite{Artoisenet:2010uu,Albaladejo:2017blx}. Finally, the neutral-charged
\(D\bar D^*\) threshold splitting may explain the different production rates in \(B^0\) and \(B^+\) decays~\cite{Wang:2022xga}.

Despite the success of the molecular picture in explaining various experimental observations, alternative interpretations of the $X(3872)$ structure have also been proposed.
Among these, the compact tetraquark scenario, in which the $X(3872)$ is described as a diquark-antidiquark state, has received considerable attention~\cite{Maiani:2004vq,Terasaki:2007uv}.
Its phenomenological implications have been further investigated in studies of production and decay processes~\cite{Maiani:2020zhr}. Recent reviews have also discussed the
molecular, compact tetraquark, and mixed configurations, reflecting the continuing debate over the internal structure of the $X(3872)$~\cite{Esposito:2025hlp}.

A key obstacle to understanding the nature of the \(X(3872)\) is the uncertainty in its mass relative to the \(D^0\bar D^{*0}\) threshold, as the precise pole position is
crucial for distinguishing between bound-state, virtual-state, and resonance poles~\cite{Kang:2016jxw,Schmidt:2018vvl,Song:2023pdq,Shi:2024llv}.  Furthermore, the radiative
decay-rate ratio, the different production rates in \(B^+\) and \(B^0\) decays, and the sizable prompt production rate in hadron collisions are all sensitive to the \(X(3872)\)
position relative to the \(D^0\bar D^{*0}\) threshold~\cite{BaBar:2008flx,Belle:2011wdj,LHCb:2014jvf,Bauer:2004bc,CMS:2013fpt}.  However, the position of the \(X(3872)\) relative
to the \(D^0\bar D^{*0}\) threshold remains uncertain. The PDG average, \(M_X=3871.64\pm0.06\) MeV, and the BESIII coupled-channel result, \(3871.63\pm0.13^{+0.06}_{-0.05}\) MeV,
are both slightly below the nominal threshold but do not exclude a mass above it~\cite{ParticleDataGroup:2026mpi,BESIII:2023hml}. By including \(D^*\to D\pi\) three-body effects,
Ji et al. found a quasi-bound-state pole about \(160\) keV below threshold, with a significance of only \(2.7\sigma\)~\cite{Ji:2025hjw}.

\begin{figure}[http]
\begin{center}
\includegraphics[bb=-80 8 1050 395, clip, scale=0.35]{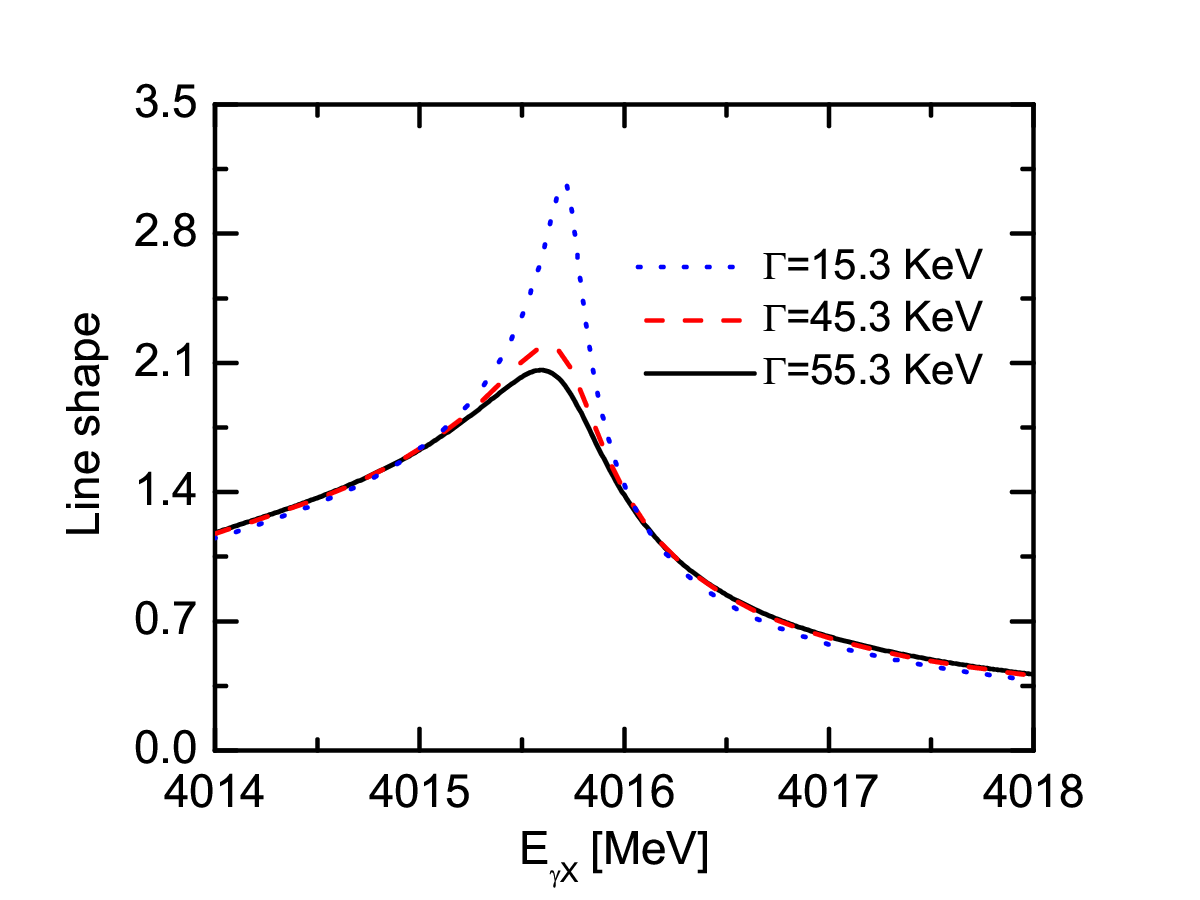}
\caption{The \(X(3872)\gamma\) line shapes for three different values of the \(D^{*0}\) width, \(\Gamma_{D^{*0}}=15.3\), \(45.3\), and \(55.3\) keV, with the
\(X(3872)\) mass fixed at 50 keV below the nominal \(D^0\bar D^{*0}\) threshold (\(\delta=-50\) keV).}
\label{cc1}
\end{center}
\end{figure}
If the \(X(3872)\) pole lies below the nominal \(D^0\bar D^{*0}\) threshold~\cite{Ji:2025hjw}, the finite \(D^{*0}\) width is essential for understanding the observed \(D^0\bar D^{*0}\)
signals in the molecular picture~\cite{Braaten:2007dw,Kang:2016jxw}. It can also substantially affect the pole position and line shape of the \(X(3872)\)~\cite{Braaten:2007dw,Kang:2016jxw,Schmidt:2018vvl,LHCb:2020xds},
yet remains experimentally poorly determined~\cite{ParticleDataGroup:2026mpi}.  A triangle-singularity-based method was proposed to determine the \(X(3872)\) mass through distinct \(X(3872)\gamma\)
line shapes above and below the \(D^0\bar D^{*0}\) threshold~\cite{Guo:2019qcn}. We reproduce the results obtained with \(\Gamma_{D^{*0}}=55.3\) keV and investigate the width dependence (see Fig.~\ref{cc1}).
The triangle-singularity-induced peak is highly width-dependent and can even disappear in the zero-width limit, as the Landau conditions are no longer satisfied for an \(X(3872)\) mass \(50\) keV below \(D^0\bar D^{*0}\) threshold~\cite{Guo:2017jvc,Huang:2024asn}. This highlights the need for either a precise measurement of the \(D^{*0}\) width or alternative approaches to extracting the \(X(3872)\) properties that are independent
of this width.

In this Letter, we propose a purely kinematic, structure-independent method to determine whether the \(X(3872)\) mass lies above or below the \(D^0\bar D^{*0}\) threshold, without relying on the finite \(D^{*0}\) width even in the molecular picture. We suggest measuring the Jacobian peak in \(X(3872)\to D^0\bar D^{*0}\), with the \(X(3872)\) produced in \(B\)-meson decays~\cite{Belle:2003nnu,CDF:2003cab,D0:2004zmu,BaBar:2004oro,LHCb:2013kgk} or particle collisions such as \(e^+e^-\) annihilation~\cite{BESIII:2013fnz,BESIII:2022bse}. A pronounced peak appears at the kinematic boundary if the \(X(3872)\) mass is above threshold, but disappears below threshold, providing a direct, model-independent probe of its mass relative to the \(D^0\bar D^{*0}\) threshold.  Jacobian peaks have been widely used in experimental particle physics, most notably in precision measurements of the \(W\)-boson mass at hadron colliders~\cite{ATLAS:2017rzl,D0:2013jba,CMS:2024lrd}.
\begin{figure}[http]
\begin{center}
\includegraphics[bb=80 560 1050 705, clip, scale=0.55]{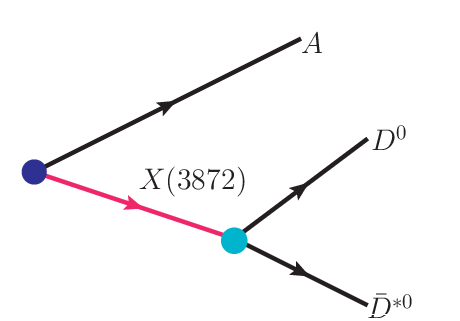}
\caption{Production of the \(X(3872)\) and its subsequent decay into \(D^0\bar{D}^{*0}\). The blue solid dot represents the production source of the \(X(3872)\), which can arise from \(B\)-meson
decays or \(e^+e^-\) collisions. A denotes an accompanying particle produced at the same source.}
\label{cc2}
\end{center}
\end{figure}

\textit{Jacobian peak}--We consider the production of the \(X(3872)\) and its subsequent decay into \(D^0\bar D^{*0}\), as illustrated in Fig.~\ref{cc2}. The \(X(3872)\) can be produced in \(B\)-meson decays, where \(A\) is a kaon~\cite{Belle:2003nnu,CDF:2003cab,D0:2004zmu,BaBar:2004oro,LHCb:2013kgk}, or in \(e^+e^-\) collisions, where \(A\) can be a photon or an \(\omega\) meson~\cite{BESIII:2013fnz,BESIII:2022bse}. The blue dot represents the production source, and \(p_4\) and \(p_5\) are the four-momenta of the \(D^0\) and \(\bar D^{*0}\), respectively. The differential decay width for a \(B\)-meson source or the differential production cross section for an \(e^+e^-\) collision source can then be expressed as~\cite{Smith:1983aa,ParticleDataGroup:2026mpi}
\begin{align}
\frac{d\Phi_{X(3872)}}{d\mu}
=\int {\cal C}|{\cal M}|^2
\left|\frac{d\cos\theta}{d\mu}\right|
d\Omega_A\,d\phi\,
dm_{D^0\bar D^{*0}}\,
\mathbf{p}_A\,\mathbf{P}_{\bar D^{*0}},
\label{eq1}
\end{align}
where \({\cal C}\) is a \(\mu\)-independent coefficient whose value depends on whether \(\Phi_{X(3872)}\) represents a decay width or a production cross section. For \(X(3872)\) production in \(B^+\)-meson decays, for example, \({\cal C}=1/[(2\pi)^5(16m_B^2)]\)~\cite{ParticleDataGroup:2026mpi}, with \(m_B\) being the \(B^+\)-meson mass.  Here, ${\cal M}$ denotes the reaction amplitude, which does not give rise to the Jacobian peak. \(\Omega_A\) is the solid angle of particle \(A\), and \(\phi\) is the azimuthal angle of the \(\bar D^{*0}\). Furthermore, \( m_{D^0\bar D^{*0}}\) denotes the invariant mass of the \(D^0\bar D^{*0}\) system, while \(\mathbf p_A\) and \(\mathbf P_{\bar D^{*0}}\) are the magnitudes of the three-momenta of particles \(A\) and \(\bar D^{*0}\) in the source and \(X(3872)\) rest frames, respectively.

\begin{figure*}[http!]
\begin{center}
\includegraphics[bb=-20 10 1050 390, clip, scale=0.45]{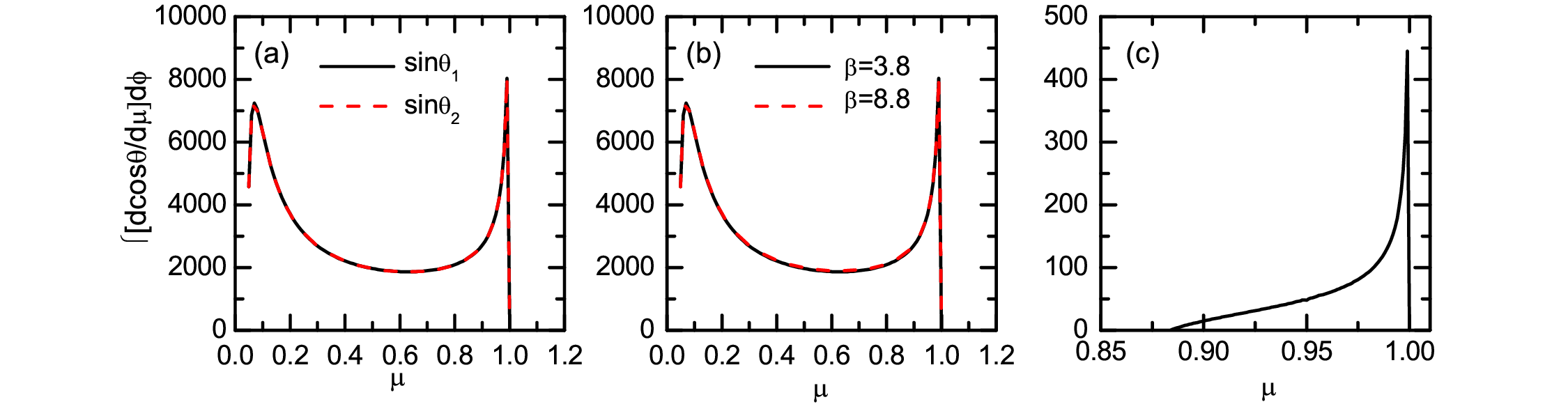}
\caption{The \(\mu\) dependence of \(\int{}[d\cos\theta/d\mu]d\phi\) for the \(X(3872)\) mass lying 60 keV above the \(D^0\bar{D}^{*0}\) threshold. (a) Results obtained with \(\beta=3.8\), where \(\sin\theta_1\) and \(\sin\theta_2\) denote the two solutions of Eq.~\ref{eq6}. (b) Ratio of the distributions for \(\beta=3.8\) and \(\beta=8.8\). (c) Results for the \(X(3872)\to\chi_{c1}\pi^0\) decay channel, replacing the \(D^0\bar{D}^{*0}\) final state considered in panels (a) and (b), with the result for \(\beta=8.8\) shown.}
\label{cc3}
\end{center}
\end{figure*}
We now examine the factor $d\cos\theta/d\mu$ in Eq.~\ref{eq1}, which is the source of the Jacobian peak.  In this factor, $\mu$ is defined as~\cite{Smith:1983aa}
\begin{align}
\mu^2 = \frac{\mathcal{M}_T^2}{\mathcal{M}_{X(3872)}^2}\label{eq1-1},
\end{align}
where $\mathcal{M}_{X(3872)}$ denotes the $X(3872)$ mass, which is reconstructed from the $D^0\bar{D}^{*0}$ invariant-mass spectrum, $\mathcal{M}_{D^0\bar{D}^{*0}}$, in this work.
The quantity $\mathcal{M}_T$ is the transverse mass of the $X(3872)$, determined by the transverse momenta of the final-state $D^0$ and $\bar{D}^{*0}$ mesons:
\begin{align}
\mathcal{M}_T^2 &= (p_{4\perp}+p_{5\perp})^2= (E_{4\perp}+E_{5\perp})^2-|\vec{p}_{4\perp}+\vec{p}_{5\perp}|^2= m_{D^0}^2 \nonumber\\
                &+m_{\bar{D}^{*0}}^2+2\bigl(\sqrt{m_{D^0}^2+p_{4\perp}^2}\sqrt{m_{\bar{D}^{*0}}^2+p_{5\perp}^2}-\vec{p}_{4\perp}\cdot\vec{p}_{5\perp}\bigr),\label{eq2}
\end{align}
where $m_{D^0}$ and $m_{\bar{D}^{*0}}$ are the corresponding meson masses, and $p_{4\perp}$ and $p_{5\perp}$ are their transverse momenta. In deriving Eq.~\ref{eq2}, we have used
$E_{\perp i}^2-p_{\perp i}^2=m_i^2$.

Combining Eqs.~\ref{eq1-1} and \ref{eq2}, we obtain the relation between $\mu$ and $\sin\theta$ in the $X(3872)$ rest frame:
\begin{align}
\mu=
\frac{
\sqrt{m_{D^0}^2+q^2\sin^2\theta}
+\sqrt{m_{\bar D^{*0}}^2+q^2\sin^2\theta}
}{
\mathcal{M}_{D^0\bar{D}^{*0}}
}\label{eq4},
\end{align}
which yields
\begin{align}
\left|\frac{d\cos\theta}{d\mu}\right|
&=
\left|
\frac{\sin\theta}{\sqrt{1-\sin^2\theta}}
\frac{d\sin\theta}{d\mu}
\right|\nonumber\\
&=
\left|
\frac{\mathcal{M}_{D^0\bar{D}^{*0}}}
{q^2\sqrt{1-\sin^2\theta}
\left(
\displaystyle\frac{1}{E_{4\perp}}
+\displaystyle\frac{1}{E_{5\perp}}
\right)}
\right|,
\label{eq3}
\end{align}
where $q$ denotes the three-momentum of the $\bar{D}^{*0}$ meson in the $X(3872)$ rest frame. The Jacobian factor diverges at $\theta=\pi/2$, corresponding to $\mu=1$ and
$\mathcal{M}_T=M_X$, thereby generating the Jacobian peak. Equation~\ref{eq4} further constrains $\mu$ to the interval $0<\mu\leq 1$.

Since the calculation is performed in the source center-of-mass frame, we must rederive the relation between $\mu$ and $\sin\theta$ given in Eq.~\ref{eq4}.
We start with the four-momenta of the $D^0$ and $\bar{D}^{*0}$ mesons in the $X(3872)$ rest frame, given by
\begin{align}
p^{*}_{5} &= \,\bigl(E_5^{*},\;q\sin\theta\cos\phi,\;q\sin\theta\sin\phi,\;q\cos\theta\bigr),\nonumber\\
p^{*}_{4} &= \,\bigl(E_4^{*},\;-q\sin\theta\cos\phi,\;-q\sin\theta\sin\phi,\;-q\cos\theta\bigr),\nonumber
\end{align}
where $E_5^{*}=({\cal{M}}_{D^0\bar{D}^{*0}}^2-m^2_{D^0}+m^2_{\bar{D}^{*0}})/(2{\cal{M}}_{D^0\bar{D}^{*0}})$, $E_4^{*}=({\cal{M}}_{D^0\bar{D}^{*0}}^2+m^2_{D^0}-m^2_{\bar{D}^{*0}})/(2{\cal{M}}_{D^0\bar{D}^{*0}})$,
and $q=\lambda({\cal{M}}^2_{D^0\bar{D}^{*0}},m^2_{D^0},m^2_{\bar{D}^{*0}})^{1/2}/(2{\cal{M}}_{D^0\bar{D}^{*0}})$ with $\lambda(\alpha, \tau, \chi) = \alpha^2 + \tau^2
+ \chi^2 - 2\alpha\tau - 2\alpha\chi- 2\tau\chi$ is the K\"{a}ll\'{e}n function.  For simplicity, the azimuthal angle of the $\bar{D}^{*0}$ meson is usually set to $\phi=0$.
However, we retain it here to facilitate comparison with the results of Ref.~\cite{Smith:1983aa}, while it can be integrated over the full azimuthal range, from $0$ to $2\pi$,
when extracting the Jacobian peak.

We then perform a Lorentz boost along the $x$- axis on $p_4^*$ and $p_5^*$ to obtain their four-momenta in the source center-of-mass frame. Substituting the boosted
momenta into Eq.~\ref{eq2}, we obtain the modified relation between $\mu$ and $\sin\theta$:
\begin{align}
a\sin^2\theta+b\sin\theta=c\label{eq6},
\end{align}
with
\begin{align}
a&=q^2{\cal{M}}^2_{D^0\bar{D}^{*0}}(u^2+\eta^2\sin^2\phi+u^2\eta^2\cos^2\phi),\nonumber\\
b&=q{\cal{M}}_{D^0\bar{D}^{*0}}(m^2_{D^0}-m^2_{\bar{D}^{*0}})(1-u^2)\beta\eta\cos\phi,\nonumber\\
c&=\{m^4_{D^0}+({\cal{M}}^2_{D^0\bar{D}^{*0}}u^2-m^2_{\bar{D}^{*0}})^2-2m^2_{D^0}\nonumber\\
&\times(m^2_{\bar{D}^{*0}}+{\cal{M}}^2_{D^0\bar{D}^{*0}}u^2)+\eta^2[{\cal{M}}^4_{D^0\bar{D}^{*0}}u^2-2{\cal{M}}^2_{D^0\bar{D}^{*0}}\nonumber\\
&\times(m^2_{D^0}+m^2_{\bar{D}^{*0}})-(m^2_{D^0}-m^2_{\bar{D}^{*0}})^2(u^2-2)]\}/4,\nonumber
\end{align}
where $\beta=\sqrt{P_\perp^2+\mathcal{M}_{D^0\bar{D}^{*0}}^2}/\mathcal{M}_{D^0\bar{D}^{*0}}$ and $\eta=\sqrt{\beta^2-1}$ are two boost-related kinematic quantities.
We treat $P_\perp$, the transverse momentum of the $X(3872)$, as a free parameter. In the massless limit of the $D^0$ and $\bar{D}^{*0}$ mesons, our result exactly
reproduces that of Ref.~\cite{Smith:1983aa}.

Solving Eq.~\ref{eq6}, we obtain two solutions for $\sin\theta$ as functions of $\mu$, denoted by $\sin\theta_1$ and $\sin\theta_2$.  By squaring these solutions and
taking their first-order derivatives with respect to $\mu$,  we can substitute the resulting expressions into the first line of Eq.~\ref{eq3} to obtain $|d\cos\theta/d\mu|$,
from which the Jacobian peak can be extracted.   Owing to the complexity of the expression, we do not present it explicitly here.  Since the expression depends on the azimuthal 
angle $\phi$, we integrate over $\phi$ throughout.

\textit{Results and Discussions}---  We find that the two solutions yield identical $\int[d\cos\theta/d\mu]d\phi$, with the quantity in brackets taken in absolute value.
To illustrate this, we show in Fig.~\ref{cc3} (a) the results for the $X(3872)$ mass lying 60 keV above the $D^0\bar D^{*0}$ threshold, with $\beta=3.8$.
We can clear find that the two solutions of Eq.~\ref{eq6} yield identical distributions of \(\int[d\cos\theta/d\mu]d\phi\). The Jacobian peak appears near $\mu=1$,
corresponding to the kinematic endpoint, and has a finite height. More interestingly, an additional finite peak emerges at $\mu=0.07$. This behavior
contrasts with the direct application of Eq.~\ref{eq3} to a $2\to2$ reaction process~\cite{Huang:2025xvv}, where the Jacobian peak occurs at the kinematic
endpoint but diverges. It also differs from the case of a reaction with two massless particles in the final state~\cite{Smith:1983aa}, where the peak
has a finite height and lies exactly at the kinematic endpoint, but no additional peak is observed.

More importantly, we find that the positions of the two peaks are insensitive to the value of \(\beta\), as shown in Fig.~\ref{cc3}(b). Specifically, for
the \(X(3872)\) mass fixed at 60 keV above the \(D^0\bar{D}^{*0}\) threshold, we compare the \(\mu\) distributions of \(d\cos\theta/d\mu\) for \(\beta=3.8\)
and \(8.8\). The two prominent peaks for \(\beta=8.8\) overlap almost perfectly with those for \(\beta=3.8\). Their heights also exhibit only minor variations:
the peak values are 7248.824 and 8039.222 for \(\beta=8.8\), compared with 7240.909 and 8032.520 for \(\beta=3.8\), respectively.
The latter peak in each case corresponds to the Jacobian peak.  Therefore, we adopt \(\beta=8.8\) in the following calculations.

Furthermore, the region \(0\leq\mu\leq0.05\) is excluded from the distribution because the solutions become complex in this region, corresponding to unphysical configurations.
This behavior depends on the decay channel considered for the \(X(3872)\). In Fig.~\ref{cc3}(c), we present the results for the experimentally observed \(X(3872)\to\chi_{c1}\pi^0\)
decay channel at \(\beta=8.8\), replacing the \(D^0\bar{D}^{*0}\) final state with \(\chi_{c1}\pi^0\). We find that the region \(0<\mu<0.884\) is unphysical, whereas \(\mu=0\)
remains physically allowed. A clear Jacobian peak is again observed at the kinematic boundary. However, the other peak found in the \(D^0\bar{D}^{*0}\) decay channel is absent.
This indicates that the Jacobian peak is a kinematic feature that persists across different decay channels, whereas the appearance of the other peak depends on the specific
decay channel.

\begin{figure}[http!]
\begin{center}
\includegraphics[bb=-50 -20 1050 330, clip, scale=0.38]{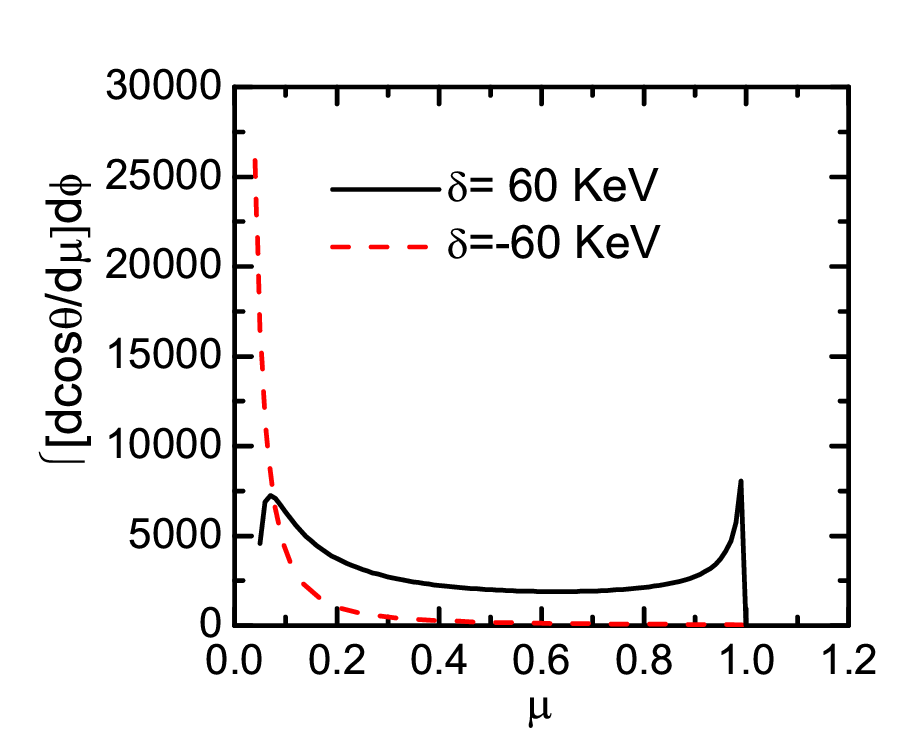}
\caption{The \(\mu\) dependence of \(\int[d\cos\theta/d\mu]d\phi\) for the \(X(3872)\) mass lying 60 keV above (black solid curve) and below (red dashed curve) the \(D^0\bar{D}^{*0}\) threshold, with \(\beta=8.8\).}
\label{cc4}
\end{center}
\end{figure}
Our primary aim is to determine whether the \(X(3872)\) mass lies above or below the \(D^0\bar{D}^{*0}\) threshold. The additional peak accompanying the Jacobian
peak in the \(D^0\bar{D}^{*0}\) decay channel could serve as a diagnostic signature for distinguishing these two scenarios.  Indeed, we find that both peaks disappear
when the \(X(3872)\) mass is set 60 keV below the \(D^0\bar{D}^{*0}\) threshold. In particular, the Jacobian peak near the kinematic boundary,
which is of particular interest to us, is no longer present. Both cases are shown in Fig.~\ref{cc4}.

There are two reasons for the disappearance of the Jacobian peak.
First, when the mass of the $X(3872)$ moves from above to below the $D^0\bar{D}^{*0}$ threshold, $q^2$ becomes negative, causing the coefficients $a$ and $b$ in Eq.~\ref{eq6},
which enter $\sqrt{1-\sin^2\theta}$, to eliminate its zero. More fundamentally, the invariant mass \(M_{D^0\bar D^{*0}}\) of the on-shell two-body system is bounded from below
by the \(D^0\bar D^{*0}\) threshold. Therefore, the disappearance of the Jacobian peak is physically consistent.
Besides the disappearance of the Jacobian peak when the \(X(3872)\) mass lies below the \(D^0\bar D^{*0}\) threshold, the peak also vanishes when its mass exactly
coincides with the threshold. This is because, under this threshold condition, the coefficients \(a\) and \(b\) in Eq.~\ref{eq6} vanish, while \(c\) vanishes only
for \(\mu=1\), resulting in the disappearance of the Jacobian peak.
\begin{figure}[http!]
\begin{center}
\includegraphics[bb=-30 8 1050 280, clip, scale=0.40]{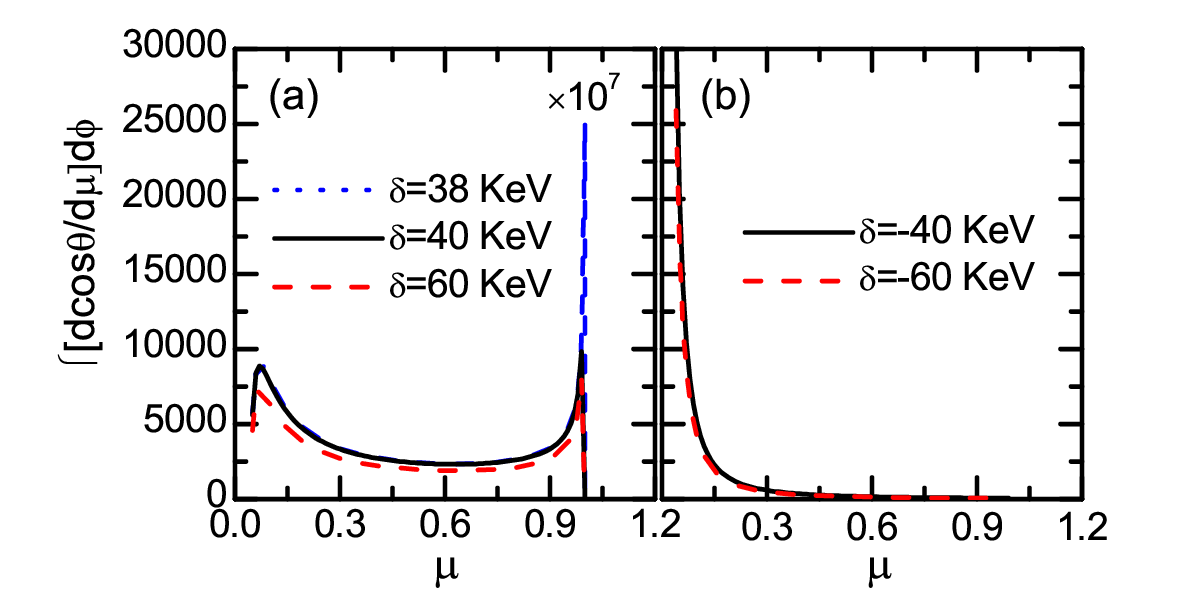}
\caption{Comparison of the $\mu$-dependent profiles of \(\int[d\cos\theta/d\mu]d\phi\) for the $X(3872)$ masses located 40 and 60 keV above and below the $D^0\bar D^{*0}$ threshold,
respectively, with $\beta=8.8$.  Additionally, we present the result for a mass 38 keV above the threshold (the blue dotted curve in panel (a)), with only its peak height reduced by
a factor of $10^7$ for better visibility.}
\label{cc5}
\end{center}
\end{figure}

Although the presence of a Jacobian peak can help determine whether the \(X(3872)\) mass lies above or below the \(D^0\bar D^{*0}\) threshold, it cannot determine
its precise mass. To illustrate this limitation, we compare the \(\mu\)-dependent profiles of \(\int[d\cos\theta/d\mu]d\phi\) for \(\delta=40\) and \(60\) keV [see Fig.~\ref{cc5}(a)],
both of which exhibit a Jacobian peak. The two profiles have nearly identical shapes and differ mainly in their magnitudes. However, since we do not have a complete expression
for Eq.~\ref{eq1}, the magnitude cannot readily serve as a criterion for distinguishing between these two cases. Nevertheless, we find that when the \(X(3872)\) mass lies no more
than 38 keV above the \(D^0\bar D^{*0}\) threshold, the Jacobian peak is significantly enhanced while remaining finite, potentially facilitating its experimental detection.
By contrast, for \(\delta=-40\) and \(-60\) keV, the corresponding profiles are even more difficult to distinguish experimentally [see Fig.~\ref{cc5}(b)].

\begin{figure}[http!]
\begin{center}
\includegraphics[bb=-80 8 1050 280, clip, scale=0.40]{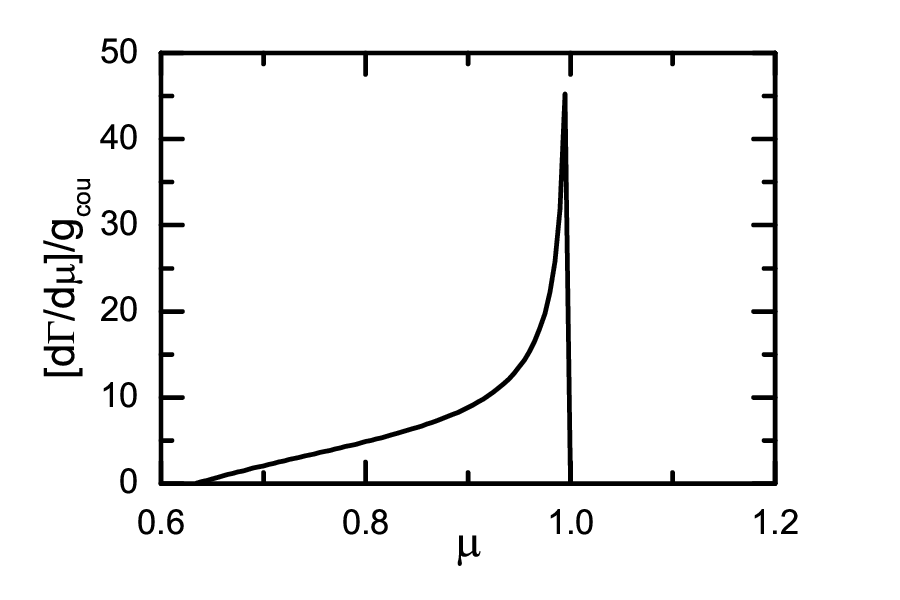}
\caption{The \(\mu\)-dependent decay-width distribution for \(B^{+}\to K^{+}X(3872)^0\to K^{+}D^0\bar{D}^{*0}\), calculated within the effective Lagrangian approach and normalized by
\(g_{\mathrm{cou}}=g_B^2g_X^2\), where \(g_B\) and \(g_X\) are the vertex coupling constants defined in Appendix~A.}
\label{cc6}
\end{center}
\end{figure}
In general, the Jacobian peak may be suppressed or even disappear if the reaction amplitude vanishes sufficiently rapidly at the kinematic endpoint~\cite{Huang:2025xvv}. Specifically, if $|{\cal M}|^2$ in Eq.~\ref{eq1} scales as $\sqrt{1-\sin^2\theta}$ [see Eq.~\ref{eq3}], the peak disappears entirely. This possibility can be tested by determining whether the angular differential cross section approaches zero at $\theta=\pi/2$. Notably, the BABAR Collaboration measured the angular distribution in $B\to X(3872)K\to D^0\bar{D}^{*0}K$ decays in 2008~\cite{BaBar:2007cmo}, using the same angle definition as in our work. Their fit results show that the distribution for $J^P=1^+$ remains nonzero at $\theta=\pi/2$, consistent with recent theoretical studies~\cite{Nakamura:2026xax}.  We therefore propose measuring the Jacobian peak in this reaction to determine whether the $X(3872)$ mass lies above or at/below the $D^0\bar{D}^{*0}$ threshold.  To illustrate its feasibility, we use a simple model (see Appendix A) with the $X(3872)$ mass set 60 keV above the $D^0\bar{D}^{*0}$ threshold and its width fixed at 1.19 MeV~\cite{ParticleDataGroup:2026mpi}. As shown in Fig.~\ref{cc6}, a pronounced Jacobian peak appears at the kinematic endpoint. For a mass 60 keV below threshold, the distribution is entirely unphysical and is omitted.
For other production mechanisms, such as $e^+e^-$ collisions, the angular distribution of $X(3872)\to D^0\bar D^{*0}$ at $\theta=\pi/2$ remains experimentally unexplored, making it difficult to assess the impact of the reaction amplitude on the Jacobian peak.

It is worth noting that the proposed method is experimentally feasible. The transverse-momentum dependence of \(X(3872)\) production has been measured by several experiments, including CMS~\cite{CMS:2013fpt}, ATLAS~\cite{ATLAS:2016kwu}, and LHCb~\cite{LHCb:2021ten}. These measurements demonstrate that \(X(3872)\) candidates can be reconstructed over a broad range of transverse momenta. Since the Jacobian peak discussed here is also related to the transverse kinematics of the final-state particles [see Eq.~\ref{eq2}], a dedicated measurement of the corresponding transverse-mass distribution in the \(D^0\bar D^{*0}\) channel should be feasible with existing experimental techniques. Notably, the \(X(3872)\) measured by CMS is produced in \(B\)-meson decays. However, CMS reconstructs the \(X(3872)\) through the \(J/\psi\pi^+\pi^-\) final state, which predominantly proceeds via an intermediate \(J/\psi\rho\) state. Since the nominal \(J/\psi\rho\) threshold lies above the \(X(3872)\) mass, the Jacobian peak discussed here cannot be observed in this final state.

\textit{Summary}---Since its discovery in 2003, the exotic hadron $X(3872)$ has attracted considerable attention, particularly because of its possible $D\bar D^*$ molecular nature. Its mass relative to the $D^0\bar D^{*0}$ threshold is crucial for understanding its nature and may help explain several puzzling observations, including its radiative decay-rate ratio, the different production rates in $B^+$ and $B^0$ decays, and its unexpectedly large prompt production rate in hadronic collisions. However, this mass difference remains poorly constrained, and existing approaches often rely on the poorly known $D^{*0}$ width.  Here, we propose a purely kinematic, structure-independent method to determine whether the $X(3872)$ mass lies above or at/below the $D^0\bar D^{*0}$ threshold by exploiting the Jacobian peak in $X(3872)\to D^0\bar D^{*0}$, with the $X(3872)$ produced either in $B$-meson decays~\cite{Belle:2003nnu,CDF:2003cab,D0:2004zmu,BaBar:2004oro,LHCb:2013kgk} or in $e^+e^-$ collisions~\cite{BESIII:2013fnz,BESIII:2022bse}.

For illustration, we consider the $X(3872)$ mass to be 60 keV above the $D^0\bar D^{*0}$ threshold. A Jacobian peak emerges near $\mu=1$, accompanied by a second peak at $\mu\approx 0.07$, with both peak positions being insensitive to the boost parameter $\beta$. The two solutions of the modified kinematic relation yield identical distributions. By contrast, both peaks disappear when the $X(3872)$ mass lies below threshold, while the endpoint Jacobian peak also vanishes when the mass exactly coincides with the threshold. These features provide a clear kinematic criterion for determining whether the $X(3872)$ mass lies above or at/below the $D^0\bar D^{*0}$ threshold.

Although our method cannot determine the precise $X(3872)$ mass, the Jacobian peak is significantly enhanced yet remains finite for masses up to 38 keV above the $D^0\bar D^{*0}$ threshold, potentially facilitating its observation. Given the current experimental capabilities, we strongly encourage the CMS Collaboration to search for the proposed Jacobian peak in $B\to X(3872)K\to D^0\bar D^{*0}K$. Its observation would directly establish whether the $X(3872)$ mass lies above or at/below threshold. For other production processes, the angular differential cross section at $\theta=\pi/2$ should first be examined, since the reaction amplitude may vanish sufficiently rapidly at the kinematic endpoint to suppress the Jacobian peak.

\section*{Acknowledgments}
This work was supported by the National Natural Science Foundation of China (Grant No. 12005177) and the Fundamental Research Funds for the Central Universities (Grant No. 2682026TPY011).

\appendix
\section{appendix-A}\label{appfd}
\begin{figure}[ht!]
\begin{center}
\includegraphics[scale=0.60]{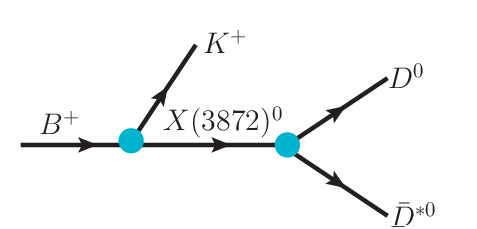}
\caption{Feynman diagram for the decay process $B^{+}\to K^{+}X(3872)^0\to K^{+}D^0\bar{D}^{*0}$.}
\label{fig:1}
\end{center}
\end{figure}

In this appendix, we employ a simple model to evaluate the full expression in Eq.~(\ref{eq1}). Our aim is to examine whether the Jacobian peak generated by the kinematic factor \(\left|d\cos\theta/d\mu\right|\) survives after the production amplitude is taken into account. Specifically, we consider the experimentally studied decay process
\[
B^{+}\to K^{+}X(3872)^0\to K^{+}D^0\bar{D}^{*0},
\]
as reported by the Belle Collaboration~\cite{Belle:2023zxm}. The corresponding Feynman diagram is shown in Fig.~\ref{fig:1}.

We employ the effective Lagrangian approach to evaluate the diagram. The relevant interaction Lagrangians are given by~\cite{Guo:2017jvc,Nakamura:2026xax}
\begin{align}
{\cal{L}}_{B^{+}K^{+}X(3872)^0}
&=g_{B}X_{\mu}^{\dagger}(3872)\partial^{\mu}K B,\nonumber\\
{\cal{L}}_{X(3872)^0D^0\bar{D}^{*0}}
&=g_{X}X_{\mu}^{\dagger}(3872)D^{*\mu}D,
\end{align}
where $g_B$ and $g_X$ are the corresponding coupling constants, with $g_B$ being dimensionless and $g_X$ having the dimension of energy (GeV). Since their magnitudes are independent of $\mu$, they affect only the overall normalization of the distribution and do not influence the emergence of the Jacobian peak. We therefore do not attempt to determine their precise values. Interested readers may constrain these couplings by fitting the differential decay distribution of $B^{+}\to K^{+}X(3872)^0\to K^{+}D^0\bar{D}^{*0}$ or the corresponding branching fractions and their ratios, using, for example, the experimental results reported by the Belle Collaboration~\cite{Belle:2023zxm}.

The resulting scattering amplitude can be expressed as
\begin{align}
{\cal{M}}={}&g_{B}g_{X}\epsilon_{\mu}^{*}
\frac{i\left(-g^{\mu\nu}+q^{\mu}q^{\nu}/m^2_{X(3872)}\right)}
{q^2-m^2_{X(3872)}+im_{X(3872)}\Gamma_{X(3872)}}ip_{\nu},
\end{align}
where, $q$, $m_{X(3872)}$, and $\Gamma_{X(3872)}$ denote the four-momentum, mass, and experimental width of the $X(3872)$, respectively, while $p$ and $\epsilon_{\mu}$ represent
the four-momentum of the final-state $K$ meson and the polarization vector of the $\bar{D}^{*0}$ meson, respectively.  Substituting the resulting reaction amplitude into Eq.~\ref{eq1}
allows us to examine whether the Jacobian peak survives in the resulting distribution.

\end{document}